%% file: main.tex
\documentclass[9pt,twocolumn,twoside]{preprint-twocol}
\templatetype{preprint-twocol-article}
\setboolean{displaywatermark}{false}
\preprintdate{December 14, 2026}

\usepackage{placeins}
\usepackage{enumitem}
\usepackage{algpseudocode}
\usepackage{pdfpages}

\graphicspath{{figures/}}

\hypersetup{pdftitle={Can a model pretrained on synthetic data accurately estimate statistics for places that surveys barely reach?},
  pdfauthor={Nora W\"urz, Steffen Popp, Timo Schmid}}

\newcommand{\UPD}[1]{#1}
\newcommand{\EqOther}[1]{Eq.~(#1)}

\title{Can a model pretrained on synthetic data accurately estimate
statistics for places that surveys barely reach?}

\author[a,1]{Nora W\"urz}
\author[a]{Steffen Popp}
\author[a]{Timo Schmid}
\affil[a]{Otto-Friedrich-Universität Bamberg, Institute for Statistics,
Bamberg, Germany}

\leadauthor{W\"urz}

\authorcontributions{N.W. and T.S. designed research; N.W. and S.P. performed
research; S.P. contributed new analytic tools; N.W. analyzed data; N.W.,
S.P., and T.S. wrote the paper.}
\authordeclaration{The authors declare no competing interests.}
\correspondingauthor{\textsuperscript{1}To whom correspondence should be
addressed. E-mail: nora.wuerz@uni-bamberg.de}

\input{sections/00_frontmatter}

\begin{document}

\maketitle
\thispagestyle{firststyle}
\ifthenelse{\boolean{shortarticle}}{\ifthenelse{\boolean{singlecolumn}}{\abscontentformatted}{\abscontent}}{}

\input{sections/01_introduction}
\input{sections/02_results}
\input{sections/03_discussion}
\input{sections/04_materials_methods}
\input{sections/06_acknowledgments}

\bibliography{references}

\IfFileExists{SI_Appendix.pdf}{\includepdf[pages=-,pagecommand={\thispagestyle{empty}}]{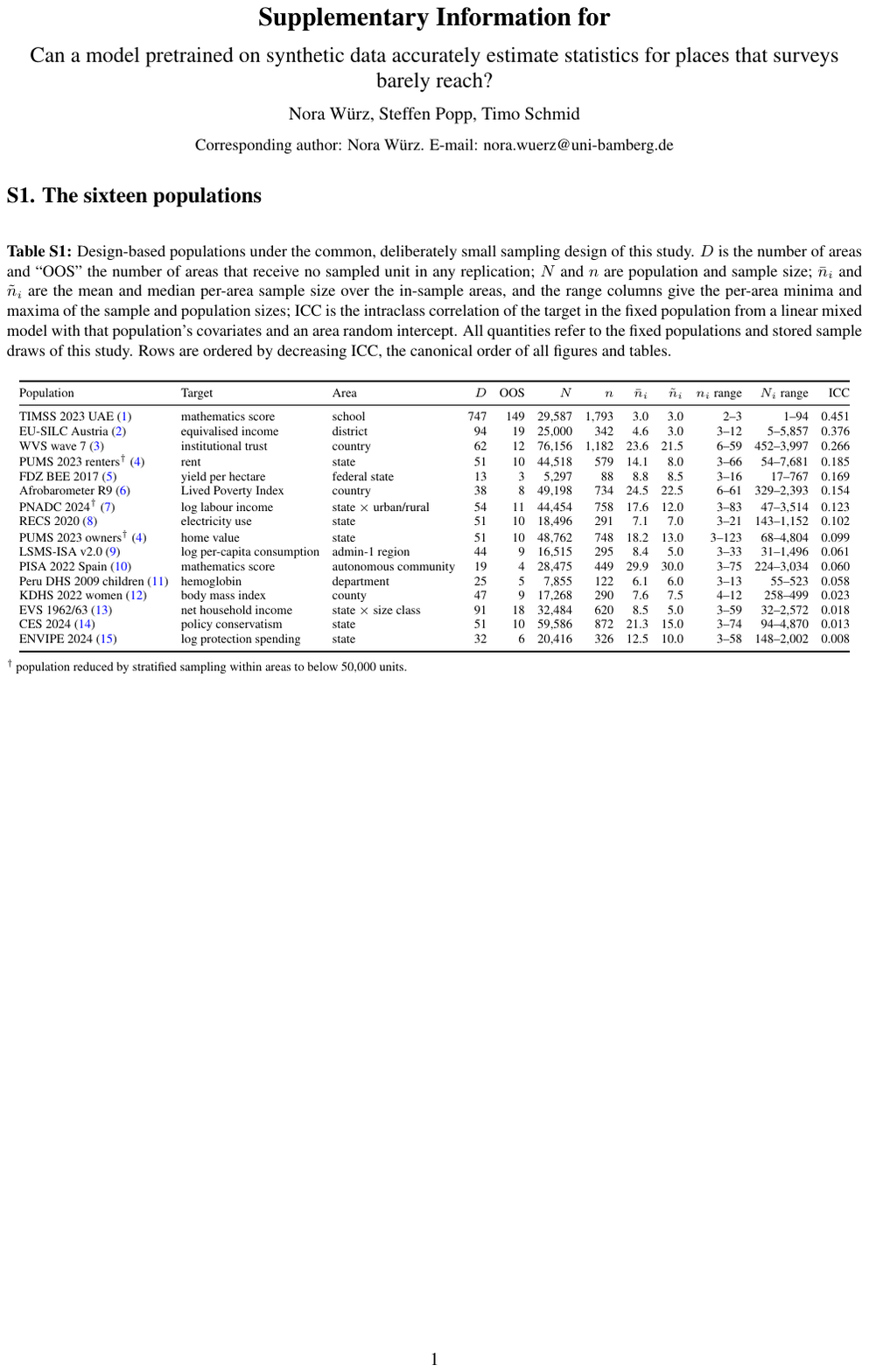}}{}

\end{document}

%% file: sections/00_frontmatter.tex
\significancestatement{%
Governments allocate resources and monitor inequality with statistics for
districts, municipalities and population groups, yet national surveys reach
few respondents in each. Statisticians bridge this gap with a model tailored
to every application. We show that a tabular foundation model, pretrained
only on synthetic data, can rival such models without application-specific
tailoring. In simulations on 16 populations from large surveys on four
continents, with median samples of 3 to 30 respondents per area, it was
never less accurate than the established approach in sampled areas. It was
the most accurate of all methods in nine, and on average for areas without
respondents. Knowledge learned from synthetic data can thus stand in for
application-specific modelling in places that surveys barely reach.}

\keywords{small area estimation $|$ disaggregated statistics $|$ tabular
foundation models $|$ mixed-effects models $|$ shrinkage estimation}

\begin{abstract}
Demand for indicators broken down by region and population group is
growing, yet the finer the breakdown, the fewer survey respondents each
group contains. Small area estimation responds with mixed models that are
tailored to each application and pool information across groups through
area-specific random effects. Tabular foundation models, such as TabPFN,
offer a different route: their assumptions are learned once from millions
of synthetic datasets and applied to new data without fitting a model.
They have proven accurate on datasets with hundreds to thousands of
observations; estimating statistics for groups of only a handful of
respondents is a harder test. We show that TabPFN estimates area means as
accurately as tailored models, without being tailored itself. In a
simulation study on 16 survey-based populations from four continents, with
median area sample sizes between 3 and 30, we compare it with the standard
linear mixed model and its machine-learning extensions. In sampled areas,
TabPFN was at least as accurate as the mixed model in all 16 populations
and the most accurate method in nine; in areas without respondents, it was
the most accurate on average. Unlike the extensions, it gained nothing from
an explicit random effect: it already pools information across areas on
its own, by about the amount a mixed model would. Pretrained models do not make random effects obsolete, but they
remove the need to specify them. Even where each group has just a handful
of respondents, models pretrained only on synthetic data can therefore
support disaggregated statistics.
\end{abstract}

%% file: sections/01_introduction.tex
\dropcap{G}overnments allocate resources, monitor inequality and evaluate policy on
the basis of statistics for small subpopulations -- districts, counties,
schools, demographic groups -- that national surveys were never designed to
describe \citep{tatem2026smallarea}. Demand for such statistics is growing -- the Sustainable
Development Goals, for instance, call for indicators disaggregated, where
relevant, by income, sex, age, race, ethnicity, migratory status, disability
and geographic location \citep{un2017sdgframework} -- and every further
breakdown leaves fewer respondents per group. Small area estimation (SAE) supplies such statistics by borrowing
strength across areas through a model \citep{rao2015sae}. The workhorse at
the unit level is the Battese--Harter--Fuller (BHF) linear mixed model
(LMM), in which an area-specific random intercept absorbs the between-area
heterogeneity that the covariates leave unexplained \citep{battese1988bhf}.
Krennmair and Schmid~\citep{krennmair2022merf} relaxed its linearity and normality assumptions
with mixed effects random forests (MERF), which pair a random forest with an
expectation--maximization (EM) loop for the random effect, building on
Hajjem et al.~\citep{hajjem2011merf}. Gradient boosting
\citep{friedman2001boosting} has entered survey statistics along the same
path: as the prediction engine of model-assisted estimators
\citep{breidt2017modelassisted, mcconville2019poststrata, dagdoug2023forests,
bhaduri2025treereview, zrnic2024crossppi}, in machine-learning poverty mapping
\citep{masaki2022nonmonetary, newhouse2025mexico, corral2025povertymapping},
and -- closest to our setting -- combined with an explicit random intercept
in mixed-effects gradient boosting \citep{messer2024megb, sigrist2022gpboost}.
What all of
these share
is a division of labour: the analyst tailors a model to each application -- functional form,
distributional assumptions, an explicit random-effects component -- and the
data are used to fit its parameters.

Tabular foundation models change that division of labour. 
We study them through TabPFN \citep{hollmann2025tabpfn}, a transformer pretrained once on millions of \emph{synthetic} tabular prediction tasks; we use its version 3.5 \citep{jaeger2026tabpfn35} and refer to it simply as TabPFN.
Applied to a new dataset, it receives the labelled sample together with the covariates of the units to be predicted, and returns a predictive distribution for each of these units without estimating any parameters from the data at hand \citep{muller2021transformers, hollmann2022tabpfn, hollmann2025tabpfn}.
Its weights can be downloaded and run locally, so the model can be applied inside the statistical office that holds the confidential microdata. Production use, however, requires a commercial licence for recent versions \citep{jaeger2026tabpfn35}.
In Bayesian terms, pretraining fixes a prior over data-generating processes --
here, millions of simulated structural causal models -- and the forward
pass approximates the resulting posterior predictive distribution given the
sample \citep{muller2021transformers, nagler2023statistical}.

Foundation models have begun to enter survey research, but as
\emph{text} models: large language models code open-ended responses
\citep{jansen2023employing}, impute item nonresponse
\citep{holtdirk2026incontext} and simulate respondents outright
\citep{argyle2023outofone, dominguezolmedo2024questioning}; an
exception is a foundation model of labour-market histories, fine-tuned to
estimate wage gaps from panel survey data \citep{vafa2025wage}.
Otherwise, the
estimation of the population quantities a survey exists to measure is left
to the classical machinery; a recent outlook on machine learning in SAE
\citep{tzavidis2025outlook} likewise centres on tree ensembles. Tabular
foundation models, by contrast, have met survey data only as raw material
-- as generic prediction tasks in their benchmarks, stripped of sampling
design and domain structure. We use one for an estimation task of
survey statistics and compare it against the random-effects estimators of
SAE.
TabPFN is no longer alone -- TabICL, TabDPT and Mitra form a growing family \citep{qu2025tabicl, ma2025tabdpt, zhangMitraMixedSynthetic2025} -- but none of them models grouped observations explicitly:
none has a random-effects component, although the prior of TabPFN-3.5
was adjusted to generate grouped data
\citep{jaeger2026tabpfn35}.
We focus on TabPFN because it is the most
prominent and most widely validated of these models -- the first published
in a leading general-science journal, and reported to outperform
gradient-boosted trees on small and medium-sized datasets without
hyperparameter tuning \citep{hollmann2025tabpfn} -- and because its
advantage is largest where data are scarce; scarcity, per area rather than
overall, is the defining difficulty of SAE.

For the tree-based learners of this literature, how the area structure
enters is settled knowledge: a flexible learner realizes its potential for
area-level estimation only when it is paired with an explicitly fitted
random intercept -- the EM loops of MERF and of mixed-effects gradient
boosting -- whereas passing the area identifier as one more categorical
input is regarded as inferior when per-area samples are small, because a
split on the identifier estimates each area's effect without the shrinkage
that small samples demand. A pretrained model reopens this design question.
It can be given the same EM loop; or it can be handed area identity as an ordinary input. The area effect is then no longer a random quantity with a variance of its own, but part of the regression function, and how strongly a sparsely observed area may move the prediction is left to the network. That network was trained to approximate the posterior predictive distribution under a prior over data-generating processes \citep{muller2021transformers, nagler2023statistical}. Any shrinkage it applies to the identifier is therefore not specified but emergent. Whether shrinkage must be \emph{specified}, as SAE practice assumes, or can \emph{emerge} from the prior a network was pretrained on is the question this paper puts at its centre.
We build both variants ourselves: TabPFN-EM embeds the
foundation model in the EM loop of mixed-effects random forests (SI
Appendix, Algorithm~S1), and its
comparison with TabPFN-ID tests which treatment such models need.

Answering that question requires a test bed that earlier studies did
not have. Model-based simulations generate data \emph{from} a mixed model and
therefore evaluate shrinkage under the very conditions that motivate it. The
design-based alternative resamples from a fixed finite population, but
published design-based studies typically rest on one or two populations and
on the sample-size allocation the original survey happened to use, so
that no two studies are comparable and no cross-population statement is
possible. We therefore built a
harmonized design-based benchmark: sixteen finite
populations built from survey data -- from income to crime, on four
continents -- each sampled under one common,
deliberately \emph{small} design. Because all sixteen are sampled under
the same design, their results are comparable, and what matters is no longer
whether an estimator wins on one population but how often it wins across
them.

Against this benchmark, we ask four
questions. (i) Does the established recipe of the SAE literature --
pair the flexible learner with an EM-fitted random intercept -- still pay
for each flexible learner, tree ensembles and the pretrained foundation
model alike, or does supplying area
membership as an ordinary input suffice? (ii) How do the foundation-model
estimators compare, in area-level accuracy and bias, with the direct
estimator, the BHF model and the tree-based estimators of
Table~\ref{tab:estimators}, in sampled and in unsampled areas and across
the sizes of the area samples? (iii) Does the value of the explicit
random effect track the between-area heterogeneity of the population, as
mixed-model theory predicts, measured as the intraclass correlation
coefficient (ICC) across sixteen populations? (iv) If the foundation
model needs no explicit random effect, what does it do with the area
identifier instead -- does it shrink area effects on its own, and by the
mixed model's factor?

%% file: sections/02_results.tex
\section*{Results}

\subsection*{Study design in brief}
We compare eleven estimators of the area mean (Table~\ref{tab:estimators}
in Materials and Methods): the direct estimator, the BHF linear mixed model (LMM),
and three base learners -- random forest (RF), gradient boosting (CatBoost)
and TabPFN -- each in three configurations that differ only in how the area
identifier enters: not at all (\emph{naive}), as a further
covariate (\emph{-ID}), or as the grouping key of an explicit random
intercept fitted by an EM loop (\emph{-EM}; MERF for the random forest).
All estimators use the same covariates (SI Appendix, Table~S2).
The design-based benchmark builds on sixteen surveys of the kind official
statistics routinely works with -- from income to educational achievement -- (SI Appendix, Table~S1). The populations
span very different types of areas -- from districts and states to countries
and schools -- and, above all, very different degrees of between-area
heterogeneity: the ICC of the target conditional on the covariates ranges
from 0.008 to 0.451, from areas that barely differ once covariates are
accounted for to areas whose differences dominate the residual variance.
Each survey is treated as a fixed finite
population -- so every area mean is known and each estimator is evaluated
against the truth -- and is sampled $S = 50$ times under one common,
deliberately small design: 20\% of
the areas are out of sample, and the sampled areas receive median per-area
samples of 3--30 units (Materials and Methods).
Estimators are evaluated by the area-level relative root mean squared error (RRMSE),
summarized as the median over each population's areas and reported
separately for sampled and unsampled areas.

\begin{figure*}[t]
\centering
\includegraphics[width=\textwidth]{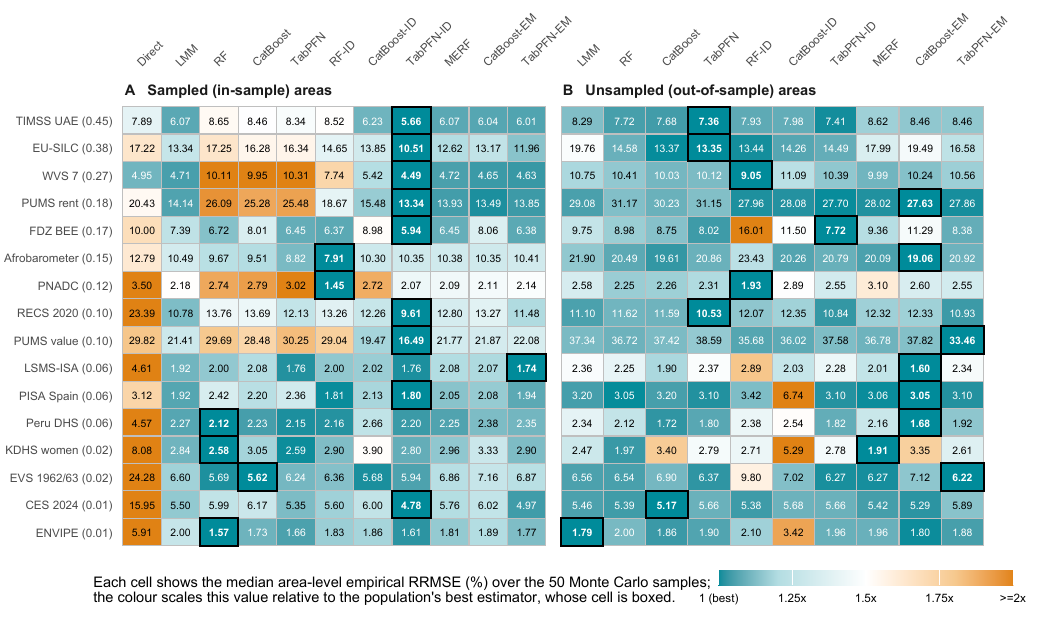}
\caption{\textbf{Accuracy of the point estimators on each of the sixteen
populations.} (\emph{A}) Sampled and (\emph{B}) unsampled areas; the direct
estimator is undefined in \emph{B}. Each cell shows the median area-level
empirical RRMSE (\%) over the $S = 50$ Monte Carlo samples; the cell colour
encodes this value as a multiple of the best estimator in that population,
whose cell is boxed and printed bold. Rows are ordered by the population's
ICC conditional on the covariates (in parentheses), highest at the top.
Which differences exceed
the Monte Carlo precision is shown in Fig.~\ref{fig:paired}.}
\label{fig:rrmse}
\end{figure*}

\subsection*{With tiny samples, borrowing strength pays}
\begin{figure}[p]
\centering
\includegraphics[width=\linewidth]{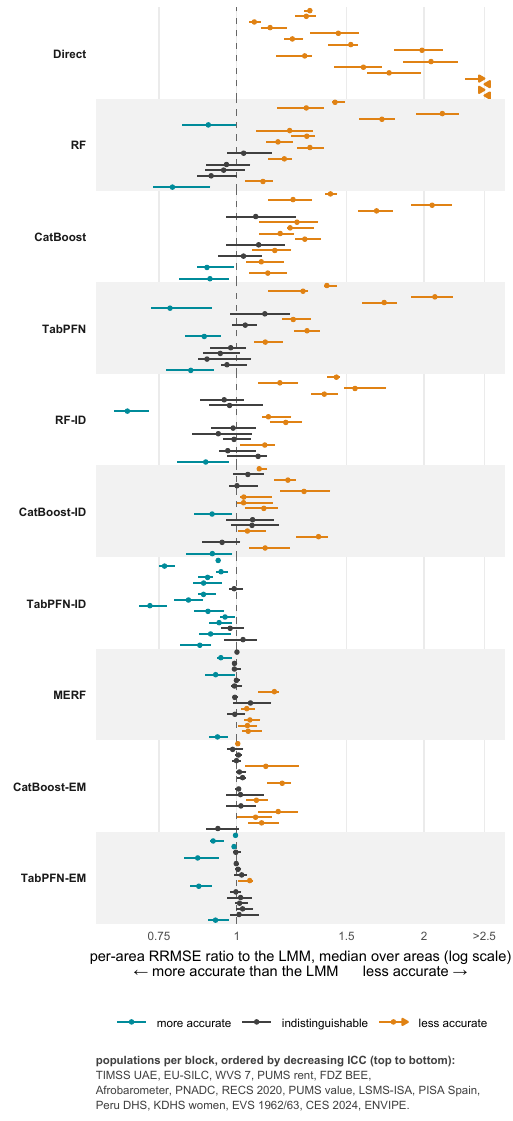}
\caption{\textbf{Which differences survive the Monte Carlo uncertainty.}
For each population, the in-sample RRMSE of the estimator is divided by
that of the linear mixed model \emph{area by area}, and shown is the median
over areas of these per-area ratios, with 95\% percentile intervals from a
paired
bootstrap over the $S = 50$ Monte Carlo samples ($B = 500$; Materials and
Methods). All estimators are evaluated on the same samples, so each
interval refers to the \emph{difference} between the estimator and the LMM:
a ratio below one means the estimator is more accurate, and the colour
marks whether the interval excludes one. One block per estimator; within
each block the sixteen populations are ordered by decreasing ICC.
Intervals beyond 2.5 are capped (arrows). The out-of-sample counterpart is
SI Appendix, Fig.~S1.}
\label{fig:paired}
\end{figure}

Fig.~\ref{fig:rrmse}A shows, for each of the sixteen populations,
the median in-sample RRMSE of every estimator. Three results stand
out. First, model-based estimation pays: relative to the direct estimator,
the LMM reduces the median RRMSE in every population, by between 5\% (WVS)
and 73\% (EVS), with a median reduction of 38\%. Second, among the
\emph{purpose-built} estimators -- those whose parameters are estimated
from the sample at hand, i.e.\ every estimator except the TabPFN variants
-- none dominates. Relative to the LMM, the tree-based variants are
within a few percent on a typical population -- the median across
populations of the Fig.~\ref{fig:paired} ratio is 1.00 for MERF, 1.01 for
CatBoost-EM, 1.04 for RF-ID and 1.05 for CatBoost-ID -- but swing in
individual ones from a third more accurate than the LMM (RF-ID on PNADC,
0.67) to half as accurate (RF-ID on WVS, 1.55);
at least one tree-based variant attains a lower median
RRMSE in 13 of 16 populations, but only in six does the lead exceed the
Monte Carlo precision of the study (Fig.~\ref{fig:paired}).
This is consistent with the documented gains of machine-learning SAE
\citep{krennmair2022merf, messer2024megb}: those gains arise where the
linear regression function is clearly misspecified and the sample is large enough for a
flexible learner to exploit it; with samples as small as ours, flexibility has
little room to earn its cost, and MERF matches the LMM rather than beating
it.
Third, the margins between
the leading estimators are moderate -- typically a few RRMSE points --
while the margins to the naive variants and to the direct estimator
are large on the populations with skewed targets. The ICC ordering of
Fig.~\ref{fig:rrmse}A makes the latter visible at a glance: the naive
variants sit close to the population's best estimator in the low-ICC rows
at the bottom of the panel and drift to multiples of it toward the high-ICC
rows at the top -- ignoring the identifier costs the more, the more the
areas differ.
The paired bootstrap over the Monte Carlo samples (Materials and
Methods; Fig.~\ref{fig:paired}) compares each estimator with the LMM
through the median of the per-area RRMSE ratios; the 95\% intervals have a
typical half-width of about six percent, so differences of that order are
resolved and smaller ones are not. Read against the LMM, each
purpose-built competitor is resolved more accurate in at most three
populations and less accurate in five to eleven, and the direct estimator is
less accurate in all sixteen (SI Appendix, Fig.~S2). The stability of the
LMM is therefore not
an artefact of Monte Carlo noise.

\begin{figure*}[t]
\centering
\includegraphics[width=\textwidth]{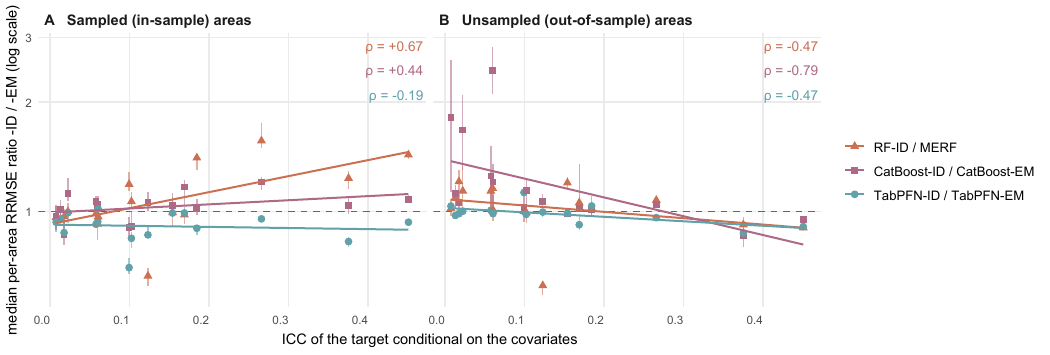}
\caption{\textbf{Where does the explicit random effect pay?}
For each population and base learner, the median over areas of
the per-area RRMSE ratios of the -ID to the -EM variant of the same learner
(RF-ID/MERF,
CatBoost-ID/CatBoost-EM, TabPFN-ID/TabPFN-EM; Materials and Methods),
plotted against the
population's ICC conditional on the covariates
(SI Appendix, Table~S1), for (\emph{A}) sampled and (\emph{B}) unsampled
areas. A ratio above the dashed line means the explicit
random effect was the better treatment of the identifier. Lines are
least-squares fits per learner, with the Spearman rank correlation between
ratio and ICC printed in the matching colour; vertical bars are 95\%
intervals of the
ratio from a paired bootstrap over the $S = 50$ Monte Carlo samples
(Materials and Methods).}
\label{fig:icc}
\end{figure*}

\subsection*{The explicit random effect pays for the tree learners in
sampled areas -- not for TabPFN}
Fig.~\ref{fig:icc}A compares, within each base learner, the identifier
as a covariate with the identifier as the grouping key of an EM-fitted
random intercept, in sampled areas. For the tree learners the
explicit random effect wins where areas differ: the median per-area ratio
RF-ID/MERF is 0.99 (above one in 7 of 16 populations) and
CatBoost-ID/CatBoost-EM 1.04 (above one in 12 of 16). Once the
bootstrap intervals are taken into account, six populations show a MERF
advantage that Monte Carlo noise cannot explain -- among them the four most
heterogeneous -- against a single resolved RF-ID advantage (PNADC); for
CatBoost, seven resolved EM advantages stand against three for the ID
variant.
This is what mixed-model theory predicts for a small-area regime: with
small per-area sample sizes the shrinkage factor $\hat\gamma_i$ of
\eqref{eq:shrinkage} is well below one, so the unshrunken estimate of
an area's effect is mostly noise and shrinking it toward zero pays.

TabPFN is the exception: on fifteen of the
sixteen populations the ratio
TabPFN-ID/TabPFN-EM is below one (0.70--0.99), in twelve of them
resolved, and on the sixteenth (LSMS-ISA) the two are indistinguishable
(1.02) -- the covariate treatment is
never beaten by the explicit random effect. Whatever produces the exception is
therefore specific to this base learner, not a general property of
conditioning on the identifier.

The comparisons so far asked \emph{how} to use the identifier; whether
to use it \emph{at all} is a separate risk (SI Appendix, Fig.~S3). As a
covariate it helps CatBoost in ten of sixteen populations and RF in
ten, and it hurts where the ICC is low (Spearman correlation of the
ID/naive ratio with the ICC: $-0.66$ and $-0.55$). The EM-fitted random
effect, by contrast, improves on the naive learner in eleven of sixteen
populations for CatBoost and ten for the random forest, and more strongly at high ICC
($-0.76$ and $-0.82$). TabPFN
again stands apart: handed the
identifier as a covariate, it improves on its naive variant in
12 of 16 populations.
\subsection*{TabPFN-ID is the most accurate estimator in sampled areas}
TabPFN-ID is not merely the better TabPFN configuration; across the
whole field, no other estimator wins as often. On the sixteen
populations it attains the lowest median in-sample RRMSE of all estimators
in nine; against the LMM its ratio never exceeds 1.02 and is
typically 0.90.
Its median RRMSE is below the
LMM's in every population (Fig.~\ref{fig:rrmse}); in the per-area
comparison of Fig.~\ref{fig:paired} this advantage is resolved in thirteen
populations, and in the remaining three (KDHS women, Afrobarometer, CES)
the two are indistinguishable (median per-area ratio 0.98--1.02)
-- TabPFN-ID is never worse than the LMM. The advantage does not
stem from the scale of the target: against an LMM with a data-driven
log-shift transformation, whose shift is estimated from each sample and
so adapts to the shape of the target's distribution
\citep{wuerz2022transformations}, it persists in fifteen of the sixteen
populations; only on EVS, an income target, does
the transformed model come out ahead (SI Appendix,
Fig.~S4).
Where it is not first, a
tree-based estimator wins in six populations and its own -EM variant in
one: it is second on ENVIPE (1.61 vs.\ 1.57 for the
naive random forest), PNADC (2.07 vs.\ 1.45 for RF-ID) and LSMS-ISA
(1.76 vs.\ 1.74 for TabPFN-EM), third on KDHS women (2.80 vs.\ 2.58 for the
naive random forest), fourth on EVS (5.94 vs.\ 5.62 for naive CatBoost) and on
Peru DHS children, and sixth on Afrobarometer (10.35 vs.\ 7.91 for RF-ID).
\subsection*{The -ID variants shrink the identifier's effect -- TabPFN
like a mixed model, the tree learners erratically}
\begin{figure*}[t]
\centering
\includegraphics[width=\textwidth]{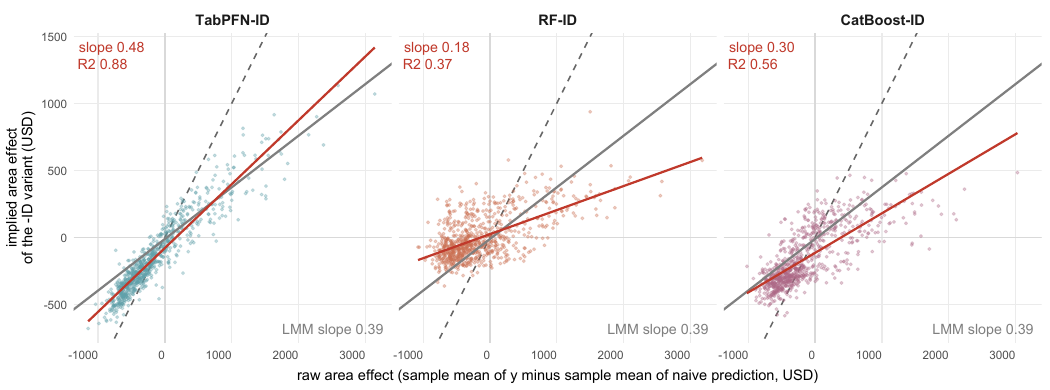}
\caption{\textbf{Implicit shrinkage: what the -ID variants do with the area
identifier (PUMS renters, areas with $n_i \le 5$).} Each point is
one sampled area in one of the $S = 50$ Monte Carlo samples: the implied
area effect of the -ID variant against the raw area effect (SI Appendix,
\EqOther{S2}). Dashed line: no shrinkage. Red line: least-squares
fit; its slope is the variant's implicit shrinkage factor, $R^2$ its
consistency. Grey line: the LMM's shrinkage factor by the same
construction (SI Appendix, Section~S11). All size groups:
Fig.~S5; CES and TIMSS:
Figs.~S6 and S7; all
populations: Fig.~S8.}
\label{fig:shrinkage}
\end{figure*}

Does TabPFN-ID pool information across areas on its own? The mixed
model pools explicitly: it takes the area's \emph{raw} effect -- how far the
sampled units' mean lies above or below what the covariates predict -- and
keeps only a fraction $\gamma_i$ of it (\eqref{eq:shrinkage}), a fraction
that is small for areas with few units and grows toward one as $n_i$
grows. We measure the same quantity for the -ID variants. For every sampled
area and Monte Carlo sample we compare the raw effect with the
\emph{implied} effect, the change in the variant's area prediction that
the identifier causes (SI Appendix, \EqOther{S2}). The slope of
implied on raw, fitted within groups of per-area sample size, is the
variant's implicit shrinkage factor; the LMM's own slope, obtained by the
same construction, is the yardstick (grey line in Fig.~\ref{fig:shrinkage}).

Fig.~\ref{fig:shrinkage} shows the smallest areas of PUMS renters,
the population where the three learners differ most. All three attenuate
the raw effect, and the attenuation weakens as $n_i$ grows (SI Appendix,
Fig.~S5). TabPFN-ID shrinks close to the mixed model's
rate -- slopes of 0.48, 0.74 and 0.84 in the three size groups against
0.39, 0.64 and 0.83 for the LMM -- and almost deterministically ($R^2$
0.88--0.95). The tree learners shrink more strongly than the LMM in every
group (slopes: random forest 0.18--0.45, CatBoost 0.30--0.71) and far less
consistently ($R^2$ 0.34--0.71 for $n_i \le 14$).
The two extremes of the ICC range repeat the pattern (SI Appendix,
Figs.~S6 and S7): on CES,
where areas barely differ, all learners shrink almost everything, TabPFN-ID
still most precisely; on TIMSS, with 598 schools of two or three students
each, TabPFN-ID shrinks like the LMM (0.66 against 0.69), the random forest
ignores the identifier (0.02) and CatBoost lies between (0.38).

The same comparison for all sixteen populations and size groups
sets each learner's implicit shrinkage factor against the LMM's on the same
areas and samples (SI Appendix, Fig.~S8 and
Dataset~S4). TabPFN-ID lies close to the diagonal -- it shrinks like the
mixed model, with a mean absolute difference of 0.07 between the two
factors. The random forest departs clearly from the diagonal (0.26) and
CatBoost lies in between (0.16); both shrink more strongly than the mixed
model almost everywhere.

\subsection*{Accuracy is not bought with bias -- except by the naive
learners}
SI Appendix, Fig.~S9A shows the relative bias (RB) in sampled areas, summarized as
throughout by the median over each population's areas. The direct
estimator is unbiased by design. The LMM, MERF,
CatBoost-EM, CatBoost-ID and TabPFN-ID are approximately unbiased in every
population (median $|\mathrm{RB}|$ never above 3.9\%) -- TabPFN-ID's
accuracy is not
bought with a systematic offset. The naive variants, TabPFN included,
overestimate the right-skewed income and rent targets by a median of
10--17\% (EU-SILC, PUMS renters). The mechanism is compression: with no
channel for area effects, every area's prediction is pulled toward the
global conditional mean -- and in a right-skewed population most area means
lie below that mean, so the typical area is overestimated. RF-ID removes
only part of this bias.
Out of sample nearly every estimator is biased on the skewed
targets, and the sign is a property of the population rather than of the
estimator: all overestimate on EU-SILC and PUMS renters, all underestimate
on PUMS owners and FDZ BEE (SI Appendix, Fig.~S9B).

\subsection*{In unsampled areas, the covariate model decides -- and TabPFN
has the best one}
Out-of-sample errors are higher; what changes is the ordering
(Fig.~\ref{fig:rrmse}B) --
and much of that change is mechanical. For an area with no sampled
unit, every estimator with an explicit random effect -- the LMM included --
sets it to zero and reduces to its covariate part (\eqref{eq:emmean}),
so it can at best tie its naive counterpart; accordingly, the naive
learners now match their -EM counterparts (the median per-area ratio
EM/naive deviates from one
by less than 10\% in at least 13 of the 16 populations). Not mechanical,
and the practical warning of this section, is the
failure of the tree-based -ID
variants: an identifier level the learner has never seen is
mapped to whatever default the implementation applies, which makes them
worse than their naive counterparts in most populations (both in
twelve of sixteen; SI Appendix, Fig.~S3C).
TabPFN again departs from the tree learners: out of sample it is the
strongest family -- a typical ratio to the LMM of 0.97 for TabPFN-ID
and for naive TabPFN, matched only by the naive random forest (0.96) --
and TabPFN-ID is resolved more accurate than the LMM in nine
populations and less accurate in two (SI Appendix, Figs.~S1 and
S2B), though neither dominates
population by population -- and, unlike the tree-based -ID variants,
TabPFN-ID does not collapse on identifier levels it has never seen
(its ratio to naive TabPFN stays within 0.92--1.04 in every population,
against up to 1.29 for RF-ID and 2.56 for CatBoost-ID;
SI Appendix, Fig.~S3C).
\subsection*{The value of the explicit random effect tracks the ICC --
in opposite directions in and out of sample}
Fig.~\ref{fig:icc} plots the ID/EM ratio of each base learner against the
population ICC. In
sampled areas the association between the ID/EM ratio and the population
ICC is positive for the tree learners (Spearman $\rho = +0.67$ for the
random forest and $+0.44$ for CatBoost) and absent for TabPFN ($-0.19$;
Fig.~\ref{fig:icc}A): the stronger the
heterogeneity, the more the explicit random effect pays the trees where
areas are
sampled. Out of sample all three agree ($-0.47$,
$-0.79$ and $-0.47$; Fig.~\ref{fig:icc}B): the higher the between-area
heterogeneity, the
\emph{smaller} the advantage of the explicit random effect for an area
without sample -- where setting the random effect to zero costs most. At
sixteen populations each
coefficient alone is only marginally supported (permutation $p = 0.07$,
$0.001$ and $0.07$ for the random forest, CatBoost and TabPFN); it is the
agreement of three structurally different learners that carries the reading.
A permutation test that permutes the ICC over the populations jointly
for the three learners, so that their dependence is preserved, rejects the
absence of a pooled association: mean $\rho = -0.58$, $p = 0.0003$
(SI Appendix, Section~S11).

\subsection*{TabPFN-ID keeps its lead where surveys barely reach}
\begin{figure*}[t]
\centering
\includegraphics[width=\textwidth]{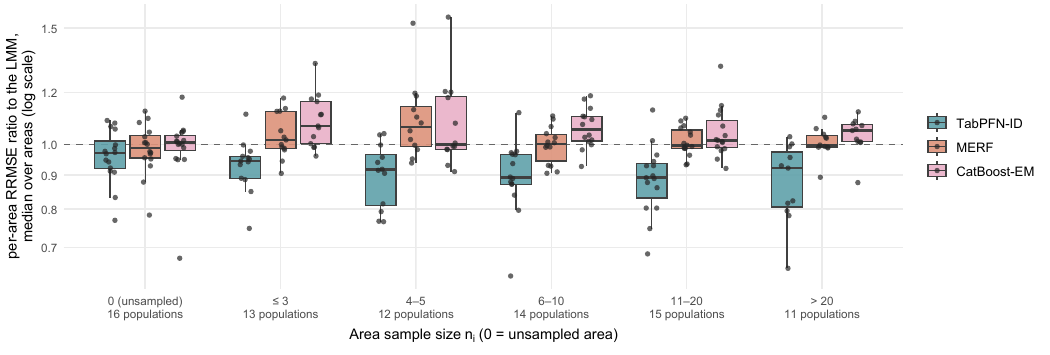}
\caption{\textbf{Accuracy relative to the LMM by area sample size.}
Areas are grouped by their sample size $n_i$, which the design fixes
across the $S = 50$ Monte Carlo samples; the first class holds the
unsampled areas, the second the areas at the design's floor of three
units (Materials and Methods). Each point is one population: the median
over its areas in that class of the per-area RRMSE ratio of TabPFN-ID,
MERF or CatBoost-EM to the LMM (log scale); a ratio below one means the
estimator is more accurate. Boxes summarize the populations represented in
a class, whose number is given below it; not every population has areas in
every class.}
\label{fig:samplesize}
\end{figure*}

Fig.~\ref{fig:samplesize} breaks the comparison with the LMM down by
the size of each area's sample, from unsampled areas and areas at the
design's floor of three units to areas with more than twenty. For the
typical population, TabPFN-ID stays ahead in every size class. Its lead is
smallest where surveys reach least: a ratio to the LMM of 0.97 in
unsampled and 0.95 in three-unit areas, against 0.89--0.92
in larger ones; in single populations and size classes the LMM can still
come out ahead. MERF and CatBoost-EM, which model the area effect
explicitly, gain nothing on the LMM in any size class; TabPFN-ID, given
the area identifier as an ordinary input, keeps its lead in all of them.

%% file: sections/03_discussion.tex
\section*{Discussion}

\subsection*{Random effects are not obsolete}
On small samples, the
case for the explicit random effect holds (Results): shrinkage is needed,
and an estimator that cannot shrink pays in
variance. The strong showing of the classical LMM should be
read in the same light: in settings where, as here, direct estimates are
too imprecise and SAE methods are needed, the linear regression function is
rarely the binding constraint -- MERF, which shares its random
effect, performs almost identically, and CatBoost-EM only slightly worse
-- and its record here is one
against tree ensembles, not against the foundation model.

\subsection*{Why TabPFN-ID is different}
TabPFN-ID is the exception: it
beats TabPFN-EM in fifteen of the sixteen populations (by 1--30\%) and ties
it on the sixteenth, and it is the
single most accurate estimator in nine. 
Our explanation is that, given the identifier as an input, TabPFN does the shrinkage itself.	The
identifier makes the area effect part of what the network predicts, and how
far a sparsely observed area may move the prediction is decided by a
network trained to approximate the posterior predictive distribution under
the prior it was pretrained on \citep{muller2021transformers, nagler2023statistical}
-- not by a variance component the analyst specifies and the data estimate. 
The comparison with the mixed model in the Results supports this
explanation. Across the sixteen populations and three size groups,
TabPFN-ID's implicit shrinkage factor matches the LMM's in size and in
behaviour: it lies close to $\gamma_i$, rises with $n_i$ and with the
ICC as $\gamma_i$ does, and is applied with little scatter
(Fig.~\ref{fig:shrinkage}; SI Appendix,
Fig.~S8).
shrinkage delegated to pretraining rather than specified in the model, and
we do not claim that the network carries out a Bayesian computation:
pretrained in-context learners need not behave like Bayesian predictors
\citep{nagler2023statistical}, and what we observe is the
behaviour, not the mechanism.
The tree-based -ID variants do not estimate each area's effect without shrinkage, as a split on the identifier might suggest: they shrink as well, but more strongly than the mixed model, and their shrinkage is erratic -- at small $n_i$ their points scatter widely around the fitted line, variance that the -EM loop removes.
The relevant contrast is therefore not shrinkage against no shrinkage, 
but calibrated against erratic shrinkage.

\subsection*{What this means for practice}
Three recommendations follow.

\emph{Use TabPFN with area identity as an ordinary input.} On the evidence
of sixteen populations it is the most accurate estimator in nine and never
worse than the classical LMM, it is approximately unbiased, and it requires
no analyst-specified model and no tuning: functional form, distributional
assumptions and the regularization of area effects come with the pretrained
network, and the area identifier simply enters as one more column.
Because its weights can be downloaded, the model runs on a
single GPU inside the institution that holds the data, so confidential
microdata never
leave it. What still separates it
from production use is uncertainty estimation, not accuracy (Limitations).
Tzavidis et al.~\citep{tzavidis2018framework} describe the production pipeline within
which such an estimator would be deployed.

\emph{If a tree-based learner is used instead, keep the explicit random
effect.} For random forests and gradient boosting the EM variant beats the
identifier-as-covariate when per-area samples are small, increasingly so
with the ICC -- and it also removes the out-of-sample trap of the -ID
variants, which map an identifier level the learner has never seen to an
implementation default. For the tree learners the identifier as a plain
covariate is a gamble that pays only where areas differ strongly; for
TabPFN it is close to a free lunch.

\emph{Expect the gain in sampled areas.} The advantage of any use of the
identifier is an in-sample advantage; out of sample the ranking collapses
to the quality of the covariate model, and nearly every estimator is
biased on skewed targets there.

Taken together, this bears directly on the demand that motivated the
study -- indicators broken down ever further, with ever fewer respondents
per group: on the evidence of sixteen populations, estimating area means
for a new breakdown requires no new model, only a new identifier column,
and the estimator need not change with the number of respondents an area
has (Fig.~\ref{fig:samplesize}).

\subsection*{Limitations}
The most consequential limitation is that no mean squared error (MSE)
estimator exists yet for TabPFN. SAE outputs are unusable in official
statistics without measures of uncertainty \citep{rao2015sae}, and
Krennmair and Schmid~\citep{krennmair2022merf} had to develop a bootstrap for MERF. The
design-based simulation determines each estimator's MSE empirically over
the Monte Carlo samples (\eqref{eq:metrics}); this is how the accuracy
advantage of TabPFN-ID was established. A real application, however, has
only one sample, and an estimator of the uncertainty from it -- analytic or
by bootstrap -- is missing (Open questions).
Second, the design is a controlled experiment using real data:
unsampled areas are drawn at random -- so they resemble the sampled
ones in their covariates -- and sampling fractions are
fixed, whereas real non-coverage and real allocations are neither. For the
same reason all estimators are unweighted -- harmless under stratified
simple random sampling of units; many surveys instead select clusters
within areas. Under informative sampling, design weights would
have to enter, and incorporating them typically requires extending the
methodology itself, as the pseudo-EBLUP does for the LMM
\citep{yourao2002pseudo}. Design-consistent versions exist for regression
trees and random forests \citep{toth2011trees, toth2024forests,
nalenz2024debiased}, but -- to our knowledge -- not for gradient boosting,
for mixed-effects machine-learning estimators, or for tabular foundation
models; extending them remains further research.
Third, unit-level SAE requires predictions for every
population unit, and this -- not the sample -- is where TabPFN's cost lies:
run locally there is no hard limit, but inference time and memory grow with
the population size. A statistical office cannot
subsample the population it must publish for, so scaling to census-size
populations is the main remaining engineering challenge for production
use\UPD{; in addition, the current TabPFN-3.5 weights are licensed for
research only, so routine production would require a commercial licence
from the provider}. Finally, we study one tabular foundation model, whose version 3.5 was
pretrained on synthetic data that include grouped datasets (exploratory
runs with its predecessors gave closely similar results); how
future versions and other members of this model family (TabICL, TabDPT, Mitra) would perform
in SAE, and whether they carry advantages of their own, is beyond the scope
of this paper.
\subsection*{Open questions}
The most pressing direction is uncertainty quantification: TabPFN's
per-unit predictive distribution is a natural starting point, but
converting it into a valid area-level MSE that accounts for the sampling
design and for the pretrained model's own uncertainty is unsolved. Beyond
it, two directions follow. First, \emph{non-linear indicators}
such as poverty and
inequality measures, which dominate applied SAE and are estimated by
simulation rather than plug-in, are untested for all estimators here.
Second, an \emph{SAE-specific prior}: the
implicit-shrinkage account of TabPFN-ID suggests that what a
pretrained model brings to SAE is
not the absence of a prior but a prior learned from a much wider class of
data-generating processes than the Gaussian random intercept -- the
question becomes ``whose prior'' -- and because the prior of a
prior-fitted network is defined by the process that generates its
pretraining data, it can be tailored to a problem class
\citep{muller2025priorfitted}. A foundation model pretrained on synthetic
populations with explicit area structure is
therefore within reach, and the benchmark of this paper provides the test
bed to evaluate it.

%% file: sections/04_materials_methods.tex
\section*{Materials and Methods}
\label{sec:materials-and-methods}

\subsubsection*{Estimators}
Table~\ref{tab:estimators} lists the eleven estimators. Two baselines need
no learner: the \emph{direct} estimator (the sample mean of the area, which
is undefined for unsampled areas) and the BHF linear mixed model
\citep{battese1988bhf}. Three base learners are used: random forests
\citep{breiman2001rf}, gradient boosting with CatBoost \citep{prokhorenkova2018catboost}, chosen for its native treatment of categorical features, and TabPFN. Each is
run in three configurations that differ only in how the area identifier
enters: \emph{naive} (not at all -- a reference for what covariates alone
can do), \emph{-ID} (as a further
covariate passed to the learner, coded as each learner requires; SI
Appendix, Section~S10) and \emph{-EM} (never shown to the learner,
used solely as the grouping key of an area random intercept fitted by an EM
loop). MERF \citep{krennmair2022merf} is the random forest's -EM variant and
keeps its established name. The direct estimator is included because it is
the estimator a
statistical office would publish without any model, and because, being
design-unbiased, it anchors the bias comparison.

\begin{table}[t]
\centering
\footnotesize
\caption{Estimators compared. ``Random effect'' indicates whether the
between-area component is modelled explicitly (LMM or EM loop); ``Area ID''
indicates whether and how area membership is used. An \emph{-ID} variant
passes the identifier to the base learner as one more input; an \emph{-EM}
variant uses it only as the grouping key for the random intercept. All
estimators except Direct and LMM have a non-linear fixed part.}
\label{tab:estimators}
\resizebox{\columnwidth}{!}{%
\begin{tabular}{@{}llll@{}}
\toprule
Group & Estimator & Random effect & Area ID \\
\midrule
Baseline & Direct      & --            & stratum   \\
Baseline & LMM (BHF)   & explicit      & grouping  \\
\midrule
Naive & RF, CatBoost, TabPFN & -- & -- \\
\midrule
ID & RF-ID, CatBoost-ID, TabPFN-ID & -- & covariate \\
\midrule
EM & MERF, CatBoost-EM, TabPFN-EM & EM loop & grouping \\
\bottomrule
\end{tabular}}
\end{table}

\subsubsection*{Mixed-model form and the EM loop}
The BHF model, and with it every -EM estimator, has the form
\begin{equation}
y_{ij} = f(\mathbf{x}_{ij}) + u_i + \varepsilon_{ij},
\quad
u_i \sim \mathcal{N}(0,\sigma^2_u),
\quad
\varepsilon_{ij} \sim \mathcal{N}(0,\sigma^2_\varepsilon),
\label{eq:mixedmodel}
\end{equation}
where $f$ captures the effect of the covariates and $u_i$ the effect of
area $i$ beyond them. For the BHF model $f$ is linear, $f(\mathbf{x}_{ij}) =
\mathbf{x}_{ij}^{T}\beta$, and $\beta$, $\sigma^2_u$ and
$\sigma^2_\varepsilon$ are estimated jointly by restricted maximum
likelihood (REML). The -EM
estimators keep the random intercept and replace $f$ by a base learner.
Because a learner cannot be fitted jointly with the random effects, $f$ and
the $u_i$ are estimated alternately in an EM loop (SI Appendix, Algorithm~S1):
the learner is fitted to the target with the current area effects removed,
and the mixed model is refitted with the learner's prediction as an offset,
until the likelihood stops changing. The
area-mean predictor is
\begin{equation}
\hat\mu_i = \bar{\hat f}_i + \hat u_i,
\qquad
\bar{\hat f}_i = \frac{1}{N_i}\sum_{j \in U_i} \hat f(\mathbf{x}_{ij}),
\label{eq:emmean}
\end{equation}
where $U_i$ is the set of the $N_i$ population units of area $i$, and
with $\hat f$ and $\hat u_i$ taken from the single likelihood fit for the
BHF model and from the final EM iteration for the -EM estimators; it
averages predictions over the \emph{population} of area $i$ and
therefore requires unit-level covariates for the whole population. In
shrinkage form,
\begin{equation}
\hat\mu_i = \bar{\hat f}_i + \hat\gamma_i
\Bigl(\bar y_i - \tfrac{1}{n_i}\textstyle\sum_{j \in s_i}\hat f(\mathbf{x}_{ij})\Bigr),
\quad
\hat\gamma_i = \frac{\hat\sigma^2_u}{\hat\sigma^2_u + \hat\sigma^2_\varepsilon/n_i},
\label{eq:shrinkage}
\end{equation}
i.e.\ $\hat u_i$ is the sample residual of area $i$ shrunk by
$\hat\gamma_i$, which approaches one as $n_i$ grows and zero as the sample
shrinks. An unsampled area has no residual to shrink, and with $n_i = 0$ the
shrinkage factor $\hat\gamma_i$ itself is zero: its random effect is
set to zero,
$\hat u_i = 0$, and \eqref{eq:emmean} reduces to
$\bar{\hat f}_i$. The -ID variants
predict every population unit with the identifier as an input, so their
predictions can differ between areas even for an area with no sampled unit.
How the learner's predictions inside the loop are held out, the
stopping rules and the loop itself are given in SI Appendix, Section~S11 
and Algorithm~S1.

\subsubsection*{Design-based populations}
SI Appendix, Table~S1 lists the sixteen finite populations. They cover
target indicators from different subject domains -- income, agriculture, housing,
health, energy, education, subjective poverty, institutional trust, political attitudes, crime and consumption --
and different types of
areas -- from districts and states to countries and schools -- and, above
all, they span the between-area heterogeneity: the ICC of
the target conditional on the covariates runs from 0.008 (ENVIPE) to
0.451 (TIMSS).
The number of areas ranges from $D = 13$ to $94$, with TIMSS as the extreme
case ($D = 747$). Sources, vintages, target definitions and all filters
applied in preparing the populations are given in SI Appendix,
Section~S3.
Each population is built from a survey file and
treated as a fixed finite population $U$: its units are the respondents,
entered unweighted, and the sampling design of the simulation is applied
within $U$ -- the standard device of design-based simulation, which makes
the area means $\mu_i$ known exactly and the reported RRMSEs exact. The
number of areas, the area sizes $N_i$ and the ICC are accordingly
properties of $U$.
\subsubsection*{Sampling design}
All sixteen populations are sampled under one common design, chosen to
place every population in the regime that motivates SAE -- direct estimates
too imprecise to be publishable for many areas -- and in which the two
treatments of the identifier remain distinguishable ($\hat\gamma_i$ well
below one), and to make
cross-population comparisons meaningful. For each population, 20\% of the
areas are set out-of-sample at random once and for all; for every remaining
area a sampling fraction $r_i$ is drawn once from a uniform distribution on
$[0.01, 0.03]$ and the allocation is fixed at
$n_i = \max\{3, \operatorname{round}(r_i N_i)\}$, capped at $N_i$. Both the
partition and the allocation are then held constant across the $S = 50$
Monte Carlo replications, in each of which the sample is drawn by
stratified simple random sampling without replacement with the areas as
strata. Selection within areas is therefore non-informative, the
standard assumption under which model-based SAE operates
\citep{rao2015sae}. The resulting samples are small by any SAE standard: overall
sampling fractions of 1.3--1.9\% (6.1\% for TIMSS, where the minimum of
three binds in nearly every school), between 88 and 1{,}793 sampled units
per population, and median per-area samples between 3 and 30
(SI Appendix, Table~S1). Because $n_i$ is proportional to $N_i$ above
the floor, large areas are sampled more heavily than small ones, as in most
real household surveys; the floor of three (capped at $N_i$ for the few
areas with fewer than three units) guarantees that the direct
estimator and the within-area sample variance exist for every in-sample
area. Replication seeds derive from one master seed and are stored with the
samples, so all estimators are evaluated on identical draws and every
comparison is paired.

\subsubsection*{Evaluation}
Estimators are evaluated at the area level against the known
finite-population area means $\mu_i$ over the $S = 50$ replications. For
each area $i$ and estimator we compute
\begin{equation}
\begin{aligned}
\mathrm{RMSE}_i &= \sqrt{\tfrac1S\textstyle\sum_s(\hat\mu_i^{(s)}-\mu_i)^2},\\
\mathrm{RRMSE}_i &= 100\,\mathrm{RMSE}_i/\mu_i,\\
\mathrm{RB}_i &= \tfrac{100}{S}\textstyle\sum_s (\hat\mu_i^{(s)}-\mu_i)/\mu_i.
\end{aligned}
\label{eq:metrics}
\end{equation}
RRMSE measures accuracy and RB the systematic offset of an estimator,
both relative to the true area mean; RRMSE is the measure of
Figs.~\ref{fig:rrmse}--\ref{fig:paired}, RB is reported in SI Appendix,
Fig.~S9.
Area-level measures are summarized \emph{within} each population by
the median over its areas, which is robust to a few extreme areas, and are
never pooled across populations; sampled and unsampled areas are reported
separately, the direct estimator existing only for the former.
The two mechanism analyses of Results -- whether the -ID variants
shrink the raw area effect (SI Appendix, Eq.~S2), and how
the ID/EM ratio depends on the ICC -- are defined in SI Appendix,
Section~S11.

\textit{Monte Carlo uncertainty.} We
quantify the Monte Carlo uncertainty of every population-level measure by a
paired bootstrap over the samples: $B = 500$ times the $S$ sample indices are
drawn with replacement, the area-level measures and their aggregation over
areas are recomputed for \emph{all} estimators from the same resampled
indices, and the standard error of each measure is taken over the $B$
replicates. Comparisons with the LMM, the reference because it exists in
every population, use the median over areas of the per-area ratio of the
estimator's RRMSE to the LMM's. Its 95\% interval is given by the 2.5th and
97.5th percentiles of this median over the $B$ resamples
(Fig.~\ref{fig:paired}).
The ID/EM ratios of Fig.~\ref{fig:icc} and the ratios to the naive
learner of SI Appendix, Fig.~S3 are built identically within each base
learner.
A
ratio whose interval excludes one is reported as resolved, i.e.
distinguishable from the LMM at the Monte Carlo precision of the study. The resampling is over Monte Carlo
samples, not over areas or populations, so the intervals describe the
precision of the simulation, not the generalization to other populations.
The intervals are per-comparison and not adjusted for multiplicity; we read
them as a precision filter on individual differences, not as hypothesis
tests.

\subsubsection*{Hyperparameter tuning}
All tree-based baselines are hyperparameter-tuned by random search,
the random forests on every replication and CatBoost once per population;
TabPFN requires no tuning. The protocol and the search spaces are given in
SI Appendix, Section~S10.

\subsubsection*{Software}
The estimators are implemented in R -- \texttt{emdi}
\citep{kreutzmann2019emdi}, \texttt{lme4} \citep{bates2015lme4},
\texttt{ranger} \citep{wright2017ranger}, \texttt{SAEforest}
\citep{krennmair2022merf}, \texttt{saeTrafo} \citep{wuerz2025saetrafo} and \texttt{catboost}
\citep{prokhorenkova2018catboost} -- and, for TabPFN-3.5
\citep{jaeger2026tabpfn35}, in Python, run locally on a single GPU for
all three variants; versions are listed in SI Appendix, Table~S4.
Generative AI (Anthropic Claude Opus 5.5, Claude Sonnet 5.5 and Claude Fable 5.1) assisted
with code and text editing; the authors reviewed all outputs and take full
responsibility for the content.

\subsubsection*{Data, Materials, and Software Availability}
All code used in this study -- the simulation pipeline, the estimator
implementations, the tuning and aggregation scripts, and the scripts that
build each fixed population from its source file (extract definitions in
SI Appendix, Section~S3) -- has been deposited at
\url{https://github.com/NoraWuerz/tabpfn-surveys-barely-reach}. What
the deposit contains beyond the code depends on the terms of
the data provider: for eight populations the prepared populations, the
sample draws and all result files are deposited; for the other eight,
whose providers restrict or do not permit redistribution, the deposit
contains the preparation code together with download or access
instructions (SI Appendix, Section~S3 and Table~S3).
Aggregated results for all sixteen populations are provided as
Datasets S1--S4, which accompany the SI Appendix and are also deposited in
the repository.

%% file: sections/06_acknowledgments.tex
\acknow{This research received no specific funding. We thank Prior Labs for
TabPFN API credits used in preliminary analyses; all reported results were
computed locally. We thank the data providers: the Research Data Centres of the Federal
Statistical Office and the Statistical Offices of the L\"ander (BEE 2017,
EVS 1962/63); The DHS Program, the Kenya National Bureau of Statistics and
the Instituto Nacional de Estad\'istica e Inform\'atica of Peru (KDHS 2022,
ENDES 2009); the World Values Survey Association (WVS wave 7); Afrobarometer
(Round 9); the IEA and the TIMSS \& PIRLS International Study Center (TIMSS
2023); the OECD (PISA 2022); the U.S. Census Bureau (ACS 2023 PUMS) and the
U.S. Energy Information Administration (RECS 2020); the Cooperative Election
Study (CES 2024); the Instituto Nacional de Estad\'istica y Geograf\'ia
(ENVIPE 2024); the Instituto Brasileiro de Geografia e Estat\'istica (PNADC
2024); the World Bank LSMS team (LSMS-ISA); and the authors of the R package
\texttt{emdi} (EU-SILC Austria). The analyses and conclusions are the
authors' own and imply no endorsement by any data provider.}

\showacknow{}